\pdfoutput=1
\documentclass[11pt,a4paper]{article}

\usepackage[T1]{fontenc}
\usepackage[utf8]{inputenc}
\usepackage{lmodern}
\usepackage[top=0.9in,bottom=0.9in,left=0.95in,right=0.95in]{geometry}
\usepackage{amsmath,amssymb}
\usepackage{graphicx}
\usepackage{xcolor}
\usepackage{microtype}
\usepackage[super,numbers,sort&compress]{natbib}
\usepackage[unicode=true]{hyperref}

\definecolor{linkblue}{RGB}{0,65,135}
\hypersetup{
    colorlinks=true,
    linkcolor=linkblue,
    citecolor=linkblue,
    urlcolor=linkblue,
    bookmarksopen=true,
    bookmarksnumbered=true,
    pdftitle={Photospheric inverse-Compton cooling sets a parsec-scale radio escape threshold in little red dots},
    pdfauthor={Tao An},
    pdfsubject={Astrophysics of Galaxies (astro-ph.GA)},
    pdfkeywords={little red dots, active galactic nuclei, radio continuum, inverse-Compton cooling, X-rays}
}

\makeatletter
\renewcommand{\@biblabel}[1]{#1.}
\makeatother

\begin{document}

\begin{center}
{\Large\bfseries Photospheric inverse-Compton cooling sets a parsec-scale radio escape threshold in little red dots}\\[1.0em]
{\large\bfseries Tao An\textsuperscript{1,*}}\\[0.45em]
{\small\textsuperscript{1}Department of Astronomy, University of Science and Technology of China, Hefei 230026, China}\\
{\small\textsuperscript{*}Correspondence: \href{mailto:antao2008@ustc.edu.cn}{antao2008@ustc.edu.cn} \quad|\quad ORCID: \href{https://orcid.org/0000-0003-4341-0029}{0000-0003-4341-0029}}
\end{center}

\vspace{0.15em}
\noindent\rule{\textwidth}{0.4pt}
\vspace{-0.35em}

\begin{abstract}
\noindent Little red dots (LRDs) at $z\gtrsim4$ are bolometrically luminous yet rarely detected in deep radio surveys or stacks, whereas several low-redshift LRD analogs show optically thin megahertz synchrotron emission. Neither sub-parsec free--free absorption nor cosmic microwave background inverse-Compton (IC) cooling accounts for faintness in parsec-scale milligauss fields. Here we show that IC cooling off the reprocessed nuclear radiation field, $u_{\mathrm{rad}}=L_{\mathrm{bol}}/(4\pi r^2 c)$ (equivalent field $B_{\mathrm{eq,rad}}\approx84\;\mathrm{mG}\,L_{45}^{1/2}(r/\mathrm{pc})^{-1}$), defines a spatial escape radius $r_{\mathrm{esc}}\approx0.45\;\mathrm{pc}\,L_{45}(\nu_{\mathrm{rest}}/\mathrm{GHz})^{1/2}(B/\mathrm{mG})^{-1/2}(v/c)^{-1}$. When dense sub-parsec cocoons slow outflows to $v\ll c$, $r_{\mathrm{esc}}$ reaches $\sim1$--$10$~pc and suppresses synchrotron emission inside $r_{\mathrm{esc}}$ by two to four orders of magnitude, while the accompanying unabsorbed IC X-rays remain below deep \textit{Chandra} and \textit{Einstein Probe} limits. Because $r_{\mathrm{esc}}$ acts at all redshifts and scales as $(1+z)^{1/2}$ at fixed observing frequency, it accounts for both the $\approx18\%$ radio detection rate of local analogs and high-redshift non-detections. The model can be tested with parsec-scale very long baseline interferometry (VLBI) imaging, a gigahertz cooling break ($\Delta\alpha=0.5$), and sub-$100$~nJy Square Kilometre Array (SKA) and Next Generation Very Large Array (ngVLA) stacks at $z\gtrsim4$.

\vspace{0.45em}
\end{abstract}

\vspace{-0.15em}
\noindent\rule{\textwidth}{0.4pt}
\vspace{0.45em}

Deep \textit{James Webb Space Telescope} (JWST) observations have revealed an abundant population of compact broad-line sources at $z\gtrsim4$ known as ``little red dots'' (LRDs).\cite{2024ApJ...963..129M,2026NatAs..10.1261I} Many models place an accreting black hole inside a dense, sub-parsec ionized electron-scattering cocoon with column density $N_e\approx(0.7\text{--}4.2)\times10^{24}$~cm$^{-2}$.\cite{2026Natur.649..574R} Despite high bolometric luminosities, $z\gtrsim4$ LRDs are rarely detected in deep radio surveys or stacks down to sub-microjansky depths,\cite{2026A&A...706A.372M} yet several low-redshift LRD analogs emit optically thin, parsec-scale megahertz synchrotron radiation recently cited against an enclosing cocoon.\cite{2026A&A...715L...3A,2026A&A...707L..17R,2026arXiv261134144W,2026arXiv261124387M} Here we show that inverse-Compton (IC) cooling off the LRD's reprocessed nuclear radiation field imposes a spatial escape threshold $r_{\mathrm{esc}}\sim1$--$10$~pc whenever cocoon confinement slows outflows to $v\ll c$, accounting for both local parsec-scale detections and high-redshift radio and X-ray faintness.

Spectral modeling places the cocoon at light-days to $\lesssim0.1$~pc,\cite{2026Natur.649..574R} where warm photoionized broad-line-region (BLR) gas spanning $0.01$--$0.07$~pc drives strong free--free absorption (FFA), with $\tau_{\mathrm{ff}}\gtrsim300$--$3\times10^{5}$ at $1.5$~GHz.\cite{2026A&A...706A.372M} Radio-detected local analogs show that synchrotron plasma can exit this dense core via an inclined super-Eddington polar funnel, mechanical feedback, or envelope dispersal, where FFA ceases. Low-frequency detections therefore trace plasma that has emerged beyond the absorbing layer and do not by themselves rule out an inner cocoon.\cite{2026arXiv261124387M}

Standard cooling arguments still fail to explain why escaped parsec-scale plasma remains radio faint. FFA acts only inside the dense gas, while cosmic microwave background (CMB) IC cooling requires $B<B_{\mathrm{CMB}}$. Parsec-scale milligauss fields in local analogs lie well outside the BLR and exceed $B_{\mathrm{CMB}}(z=6)$ by two orders of magnitude. Although any active galactic nucleus (AGN) of equal bolometric luminosity $L_{\mathrm{bol}}$ produces the same radiation density $u_{\mathrm{rad}}(r)=L_{\mathrm{bol}}/(4\pi r^2 c)$, radio-loud quasar jets stay relativistic and strongly magnetized out to kiloparsec scales, while ordinary radio-quiet AGN winds expand without a $<0.1$~pc enclosing cocoon. When dense LRD cocoons decelerate outflows to $v\ll c$, however, photospheric IC cooling strongly suppresses synchrotron emission on parsec scales whenever relativistic electrons are present.

\begin{figure}[t]
\centering
\includegraphics[width=0.98\textwidth]{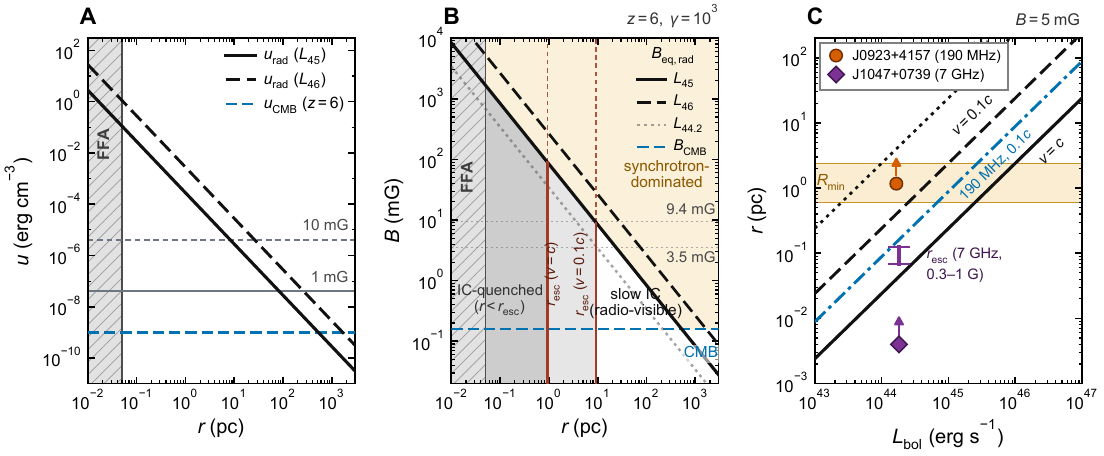}
\caption{\textbf{The photospheric inverse-Compton exclusion zone in little red dots.} (A) Radiation and magnetic energy densities versus radius for $L_{45}$ (solid) and $L_{46}$ (dashed), $z=6$ CMB (blue dashed), and $1$ and $10$~mG fields (gray), with hatching marking the sub-parsec FFA cocoon ($r\le0.05$~pc). (B) The $(r,B)$ plane at $z=6$ for $\gamma=10^3$ (rest-frame $21$~GHz, observed $3$~GHz, in $5$~mG). For $L_{45}$, synchrotron dominates in the amber region above $B_{\mathrm{eq,rad}}(r)$ (thick black) and $B_{\mathrm{CMB}}(z=6)$ (blue dashed). Photospheric IC quenching acts where $B<B_{\mathrm{eq,rad}}$ and $r<r_{\mathrm{esc}}$ (dark and light gray shading for $v=c$ and $0.1c$); slow IC cooling beyond $r_{\mathrm{esc}}$ permits radio visibility, while CMB IC dominates beyond $r_{\mathrm{cross}}$ below $B_{\mathrm{CMB}}$. The dotted black curve ($L_{44.2}$) shows $B_{\mathrm{eq,rad}}$ for J0923$+$4157, crossing its $3.5$--$9.4$~mG fields at $3.6$--$9.7$~pc. (C) $r$ versus $L_{\mathrm{bol}}$ at $B=5$~mG, showing $r_{\mathrm{esc}}$ from equation~(\ref{eq:scaling}) at $1.4$~GHz ($v=c$, $0.1c$, $0.01c$; black) and $190$~MHz ($0.1c$; blue dash-dotted), the amber $R_{\mathrm{min}}\approx0.6$--$2.4$~pc LoTSS band, and $T_b\le10^{12}$~K lower limits for J0923$+$4157 ($1.2$~pc, $190$~MHz) and J1047$+$0739 ($0.004$~pc, $7$~GHz). The purple bracket shows J1047$+$0739's $7$~GHz $r_{\mathrm{esc}}$ ($0.07$--$0.13$~pc at $v=0.1c$) for a compact-core equipartition field $B\approx0.3$--$1$~G.}
\label{fig:phase}
\end{figure}

For an isotropic luminosity $L_{\mathrm{bol}}=10^{45}L_{45}$~erg\,s$^{-1}$, $u_{\mathrm{rad}}(r) \approx2.8\times10^{-4}\,L_{45}\,(r/\mathrm{pc})^{-2}$~erg\,cm$^{-3}$ corresponds via $u_{\mathrm{rad}}=B_{\mathrm{eq,rad}}^2/(8\pi)$ to
\begin{equation}
  B_{\mathrm{eq,rad}}(r) \approx 84\;\mathrm{mG}\,
  L_{45}^{1/2}
  \!\left(\frac{r}{1\;\mathrm{pc}}\right)^{\!-1}.
  \label{eq:Brad}
\end{equation}
Since $B_{\mathrm{CMB}}(z)=3.25\,(1+z)^2\;\mu\mathrm{G}$ reaches only $0.16$~mG at $z=6$ and $0.39$~mG at $z=10$ (Figure~\ref{fig:phase}A), nuclear light outcompetes the CMB inside $r_{\mathrm{cross}}(z)\approx530\;\mathrm{pc}\,L_{45}^{1/2}[(1+z)/7]^{-2}$, which is $1.7$~kpc for $L_{46}$ at $z=6$ and $210$~pc for $L_{45}$ at $z=10$, exceeding CMB cooling by $(B_{\mathrm{eq,rad}}/B_{\mathrm{CMB}})^2\sim10^4$--$10^7$ across $0.2$--$3$~pc.

When $B<B_{\mathrm{eq,rad}}$, radiative losses favor IC over synchrotron as $L_{\mathrm{sync}}/L_{\mathrm{IC}}=u_B/u_{\mathrm{rad}}=(B/B_{\mathrm{eq,rad}})^2$, yet radio quenching occurs only if the Thomson cooling time $t_{\mathrm{IC}}(r,\gamma)=3\pi m_e c^2 r^2/(\sigma_T L_{\mathrm{bol}}\gamma)\approx3.5\;\mathrm{yr}\,L_{45}^{-1}(r/\mathrm{pc})^{2}(\gamma/10^3)^{-1}$, which is just $13$~days at $0.1$~pc, is shorter than the expansion time $t_{\mathrm{dyn}}=r/v$. Thermalization by the $\sim5000$~K photosphere with $h\nu_0\sim1$~eV\cite{2026Natur.649..574R} keeps scattering deep in the Thomson regime, with $\gamma h\nu_0/m_e c^2\sim2\times10^{-3}\ll1$. In anisotropic funnel geometries, polar beaming raises the local radiation density above $L_{\mathrm{bol}}/(4\pi r^2 c)$, further enhancing IC cooling, while even unthermalized $\sim30$~eV funnel photons keep $\gamma\sim10^2$--$10^3$ electrons free of strong Klein--Nishina suppression because $4\gamma h\nu_0/m_e c^2\approx0.02$--$0.24<1$.

Equating $t_{\mathrm{IC}}(r_{\mathrm{esc}})=r_{\mathrm{esc}}/v$ defines the escape radius $r_{\mathrm{esc}}=\sigma_T\gamma L_{\mathrm{bol}}/(3\pi m_e c^2 v)$, or $\approx0.93\;\mathrm{pc}\,L_{45}(\gamma/10^3)(v/c)^{-1}$. That gives $\sim1$~pc for $v\sim c$ and $\sim9$~pc for $v\sim0.1c$ at $L_{45}$ and $\gamma=10^3$ (Figure~\ref{fig:phase}B). Eliminating $\gamma$ via the critical frequency $\nu_{\mathrm{c}}=(3/2)\gamma^2\nu_L\approx4.2\;\mathrm{GHz}\,(B/\mathrm{mG})(\gamma/10^3)^2$ at rest-frame $\nu_{\mathrm{rest}}$ gives
\begin{equation}
  r_{\mathrm{esc}}\approx0.45\;\mathrm{pc}\,
  L_{45}
  \!\left(\frac{\nu_{\mathrm{rest}}}{1\;\mathrm{GHz}}\right)^{\!1/2}
  \!\left(\frac{B}{1\;\mathrm{mG}}\right)^{\!-1/2}
  \!\left(\frac{v}{c}\right)^{\!-1}.
  \label{eq:scaling}
\end{equation}
Using the pitch-angle-averaged synchrotron peak $\nu_{\mathrm{peak}}\approx0.23\nu_{\mathrm{c}}$ raises this prefactor to $\approx0.95$~pc. At fixed observing band, $\nu_{\mathrm{rest}}=(1+z)\nu_{\mathrm{obs}}$ introduces a $(1+z)^{1/2}$ widening at high redshift. In $5$~mG, rest-frame $1.4$~GHz with $\gamma\approx260$, $190$~MHz with $\gamma\approx95$, and $z=6$ observed $3$~GHz with $\nu_{\mathrm{rest}}=21$~GHz and $\gamma\approx10^3$ yield $r_{\mathrm{esc}}\approx2.4$, $0.9$, and $9.3$~pc at $L_{45}$ and $v=0.1c$ (Figure~\ref{fig:phase}B,C). Relativistic quasar jets ($\Gamma\gg1$) largely evade strong IC losses because trailing nuclear photons are de-boosted to $u'_{\mathrm{rad}}\approx u_{\mathrm{rad}}/(4\Gamma^{2})$, while scattered photons are boosted by $\sim\Gamma^{2}$, and jet bases reach $B\gtrsim B_{\mathrm{eq,rad}}$. If dense LRD cocoons\cite{2026Natur.649..574R} decelerate outflows to $v\ll c$, however, plasma experiences the full $u_{\mathrm{rad}}$ and $r_{\mathrm{esc}}\propto v^{-1}$ expands across parsec scales.

For continuous electron injection with power $P_e(\gamma)$ and $B<B_{\mathrm{eq,rad}}$ ($t_{\mathrm{sync}}\gg t_{\mathrm{IC}},t_{\mathrm{dyn}}$), photospheric IC cooling suppresses synchrotron output relative to an identically magnetized adiabatic outflow ($L_{\mathrm{sync,0}}\equiv P_e\,t_{\mathrm{dyn}}/t_{\mathrm{sync}}$) by
\begin{equation}
  \frac{L_{\mathrm{sync}}}{L_{\mathrm{sync,0}}}
  =\frac{1}{1+t_{\mathrm{dyn}}/t_{\mathrm{IC}}}
  =\frac{1}{1+r_{\mathrm{esc}}/r}.
  \label{eq:supp}
\end{equation}
Inside $r_{\mathrm{esc}}$, electrons cool in situ with $L_{\mathrm{sync}}/P_e\approx(B/B_{\mathrm{eq,rad}})^2$, cutting radio output by $r/r_{\mathrm{esc}}$ below $L_{\mathrm{sync,0}}$ and by $2$--$4$ orders of magnitude relative to magnetically dominated fast cooling. Beyond $r_{\mathrm{esc}}$, IC quenching lifts and adiabatic losses dominate ($L_{\mathrm{sync}}/P_e\approx t_{\mathrm{dyn}}/t_{\mathrm{sync}}$).

For power-law injection $Q(\gamma)\propto\gamma^{-p}$, with $S_\nu\propto\nu^{-\alpha}$, slow-cooling emission at fixed $\nu_{\mathrm{rest}}$ scales as $\nu L_\nu\propto r\,B^{(p+1)/2}v^{-1}$, or $r B^{3/2}$ for $p=2$, so a flux-frozen conical jet with $B\propto r^{-1}$ fades as $r^{-(p-1)/2}$, namely $r^{-0.5}$--$r^{-0.7}$ for $p=2$--$2.4$. Observable brightening thus requires in situ shock re-acceleration in compressed ambient fields declining more slowly than $r^{-2/(p+1)}$, flattening the optically thin spectrum by $\Delta\alpha=0.5$, or a relativistic polar outflow maintaining $B\gtrsim B_{\mathrm{eq,rad}}$.

Following $\gamma_{\mathrm{f}}^{-1}=\gamma_{\mathrm{i}}^{-1}+[\sigma_T L_{\mathrm{bol}}/(3\pi m_e c^2 v)](r_{\mathrm{i}}^{-1}-r_{\mathrm{f}}^{-1})$, integrating $-d\gamma/dt$ from $0.1$ to $1$~pc for $L_{45}$ and $v=0.1c$ limits advected electrons to $\gamma_{\max}\approx12$ even for $\gamma_{\mathrm{i}}\to\infty$. Local parsec-scale re-acceleration is required. In a relativistic polar funnel, discrete-knot Doppler beaming with $\delta^{3+\alpha}\approx 60$--$5000$ for $\delta=3$--$10$ and $\alpha=0.7$ can offset IC losses along narrow sightlines of solid angle $\sim\Gamma^{-2}$; for a steady jet the corresponding boost is $\delta^{2+\alpha}\approx20$--$500$, so source tests must constrain beaming.

Because the same power-law electrons with total injected power $P_{e,\mathrm{tot}}$ upscatter $5000$~K photons from $\langle h\nu_0\rangle\approx1.16$~eV to $h\nu_{\mathrm{IC}}\approx3.9$~keV$\,(\gamma/50)^2$, X-rays provide an independent check. At $z\approx5$--$6$, \textit{Chandra}'s $0.5$--$7$~keV band samples rest-frame $3$--$49$~keV, corresponding to $\gamma_X\approx44$--$180$ adjacent to the radio-emitting electrons, and IC X-rays produced outside the Compton-thick cocoon escape unabsorbed. Since $r_{\mathrm{esc}}\propto\gamma$, X-ray electrons cool rapidly inside $r_{\mathrm{esc}}(\gamma_X)\approx0.4$--$1.7\;\mathrm{pc}\,L_{45}(v/0.1c)^{-1}$, which reaches $4$--$17$~pc for $v\le0.01c$, radiating a fraction $f_X\approx0.1$--$0.25$ of $P_{e,\mathrm{tot}}$ as IC X-rays for $p=2.0$--$2.5$ and $\gamma_{\min}=2$--$10$. Deep \textit{Chandra} stacks reaching $L_X/L_{\mathrm{bol}}\lesssim10^{-3.5}$--$10^{-4}$\cite{2024ApJ...974L..26Y} therefore constrain $P_{e,\mathrm{tot}}/L_{\mathrm{bol}}\lesssim10^{-3}$ within $r\lesssim r_{\mathrm{esc}}(\gamma_X)$. This limit relaxes toward $\sim10^{-2}$ at $r\sim5$~pc for $v\sim0.1c$, where X-ray electrons are slow-cooling while GHz electrons remain IC-quenched. Modest outflows with $P_{e,\mathrm{tot}}\lesssim10^{-4}$--$10^{-3}L_{\mathrm{bol}}$ satisfy both bands simultaneously. In the slow-cooling parsec-scale zone of J0923$+$4157, at $r\approx1.2$~pc with $u_{\mathrm{rad}}/u_B\approx9$--$66$, $(\nu L_\nu)_X/(\nu L_\nu)_R=(u_{\mathrm{rad}}/u_B)(\gamma_X/\gamma_R)^{3-p}\approx4$--$22$ for $p=2.4$, $\gamma_X\approx57$ at $5$~keV, and $\gamma_R\approx220$--$355$. With J0923$+$4157's homogenized $1.4$~GHz efficiency $\log\mathcal{R}_{\mathrm{bol}}=-4.70$, or $-5.0$ in its fainter 1994 state, and a $2$--$10$~keV band factor of $1.57$, this yields $L_{2\text{--}10\,\mathrm{keV},\mathrm{IC}}/L_{\mathrm{bol}}\approx10^{-3.9}$--$10^{-3.2}$, or $10^{-4.2}$--$10^{-3.5}$ in the fainter state, well below its pointed \textit{Einstein Probe} upper limit of $L_X/L_{\mathrm{bol}}<10^{-1.8}$, i.e.\ $\log[L_X/\mathrm{erg\,s}^{-1}]<42.45$.\cite{2026ApJ..1012L...7C}

Unlike $(1+z)^4$ CMB quenching, photospheric IC cooling acts at every redshift, so radio detectability tracks escape across $r_{\mathrm{esc}}$. Among 44 local analogs at $z=0.1$--$0.9$, only 8, or $\approx18\%$, are radio detected.\cite{2026A&A...715L...3A,2026arXiv261134144W} Five are detected at rest-frame $\sim190$~MHz, where $T_b\le10^{12}$~K implies $R_{\mathrm{min}}\approx0.6$--$2.4$~pc. For $L_{\mathrm{bol}}\sim10^{44.2\text{--}44.7}$~erg\,s$^{-1}$ and $v=0.1c$, $190$~MHz electrons with $\gamma\approx70$--$115$ in $3.5$--$9.4$~mG have $r_{\mathrm{esc}}\approx0.1$--$0.5$~pc (Figure~\ref{fig:phase}C), placing all five in the slow-cooling radio-visible regime, including J0923$+$4157 despite $B<B_{\mathrm{eq,rad}}(1.2\;\mathrm{pc})\approx28$~mG. Among the three gigahertz-only detections, the low-frequency-absorbed core J1047$+$0739, with $L_{\mathrm{bol}}\approx1.8\times10^{44}$~erg\,s$^{-1}$ and $R_{\mathrm{min}}\approx0.004$~pc at $7$~GHz,\cite{2026A&A...707L..17R,2026arXiv261134144W} has $B_{\mathrm{eq,rad}}(0.004\;\mathrm{pc})\approx8.9$~G; even for a compact-core equipartition field $B\approx0.3$--$1$~G with $B\ll B_{\mathrm{eq,rad}}$, equation~(\ref{eq:scaling}) gives $r_{\mathrm{esc}}\approx0.07$--$0.13$~pc at $v=0.1c$ or $0.007$--$0.013$~pc at $v=c$ (Figure~\ref{fig:phase}C), and $t_{\mathrm{IC}}\approx1.5$--$2.8$~days, dropping to hours at $5$~mG. Its $7$~GHz emission thus requires continuous acceleration or a larger radius, with FFA/SSA and IC losses jointly lowering its radio efficiency an order of magnitude below J0923$+$4157.\cite{2026arXiv261134144W} Beyond $r_{\mathrm{esc}}$, synchrotron output reflects the parsec-scale volume and magnetic field and is not set by the nuclear gas column, explaining both the low detection rate and weak coupling to nuclear absorption.

Crossing $r_{\mathrm{esc}}$ also sets the timescale for multi-decade variability.\cite{2026A&A...715L...3A} For J0923$+$4157 at $z\approx0.323$ with $\log\,[L_{\mathrm{bol}}/\mathrm{erg\,s}^{-1}]=44.22$,\cite{2026A&A...715L...3A} rest-frame $1.85$--$4.0$~GHz emission in $B\approx3.5$--$9.4$~mG probes $\gamma\approx(2\text{--}5)\times10^{2}$, giving $r_{\mathrm{esc}}\approx0.3$--$0.8$~pc at $v=0.1c$, or $1.2$~pc at $v\sim0.05c$, and $t_{\mathrm{IC}}\approx60$--$140$~yr at $1.2$~pc, or $60$--$90$~yr at $3.5$~mG, comparable to $r/v\approx39$~yr. Given uncertainties in $\gamma$, $B$, and $v$, these timescales match the observed $26$-yr $1.4$~GHz brightening\cite{2026A&A...715L...3A} in order of magnitude, consistent with an outflow shock crossing $r_{\mathrm{esc}}$ into a compressed circumnuclear medium.

Sustaining radio suppression across a $\gtrsim10^{6}$--$10^{7}$~yr active phase imposes a dynamical constraint beyond instantaneous cooling. Because $t_{\mathrm{esc}}=r_{\mathrm{esc}}/v\propto L_{\mathrm{bol}}\,\nu_{\mathrm{rest}}^{1/2}B^{-1/2}v^{-2}$ spans only $10^{2}$--$10^{3}$~yr at $v\sim0.1c$, long-lived suppression requires cocoon-frustrated outflows at $v\lesssim0.01c$, for which $t_{\mathrm{esc}}\sim10^{5}$--$10^{7}$~yr, or a steady wind stalling at a termination shock inside $r_{\mathrm{esc}}$. Because radiative shocks and gas infall rebuild a sub-parsec cocoon on its dynamical time $t_{\mathrm{dyn,c}}\sim1$--$10$~yr, and prompt blowout requires mechanical power $P_{\mathrm{kin}}\gtrsim E_{\mathrm{bind}}/t_{\mathrm{dyn,c}}\sim10^{43}$--$10^{44}$~erg\,s$^{-1}$, modest outflows with $P_{e,\mathrm{tot}}\lesssim P_{\mathrm{kin}}\lesssim10^{42}$~erg\,s$^{-1}$ remain confined until accretion supply wanes. The $\approx18\%$ local detection rate then marks lower-$L_{\mathrm{bol}}$ or cleared-cocoon systems, while higher $L_{\mathrm{bol}}$, $(1+z)^{1/2}$ widening, and flux dilution keep $z\gtrsim4$ LRDs below stacking limits, with $\mathcal{R}\equiv\nu L_\nu/L_{\mathrm{bol}}\approx10^{-5.5}$ near the 44-analog mean of $10^{-6.0}$--$10^{-5.3}$,\cite{2026A&A...706A.372M,2026arXiv261134144W} without invoking CMB quenching in $>500$~pc halos outside JWST hosts.\cite{2026NatAs..10.1261I}

Three observational signatures distinguish photospheric IC cooling from intrinsically jet-free nuclei with $P_{e,\mathrm{tot}}\to0$, which fail to explain the $\gtrsim1$~pc synchrotron emitters already seen in X-ray-weak local analogs: (i) parsec-resolution VLBI imaging of local analogs separating compact high-$T_b$ cores with $r\lesssim r_{\mathrm{esc}}$ from resolved escaped plasma at $r>r_{\mathrm{esc}}$, while constraining Doppler beaming and $v$; (ii) a gigahertz IC cooling break $\nu_{\mathrm{break}}\propto r^{2}v^{2}B\,L_{\mathrm{bol}}^{-2}$ where $r_{\mathrm{esc}}(\nu_{\mathrm{break}})=r$, steepening optically thin spectra by $\Delta\alpha=0.5$; and (iii) unabsorbed IC X-rays at $L_{2\text{--}10\,\mathrm{keV},\mathrm{IC}}/L_{\mathrm{bol}}\approx10^{-3.9}$--$10^{-3.2}$ in radio-bright local analogs, together with sub-$100$~nJy Square Kilometre Array and Next Generation Very Large Array stacks at $z\gtrsim4$ to probe the photospheric IC floor.

\vspace{0.8em}
\section*{References}
\begingroup
\small
\renewcommand{\section}[2]{}

\endgroup

\end{document}